\documentclass[sigconf,nonacm]{acmart}

\setcopyright{none}
\begin{document}

\title{DevMem: An Efficient On-Device Personal Memory System for Smartphones}

\author{Jiahe Dou, Bufang Yang, Liran Dong, Guoliang Xing, Zhenyu Yan}

\affiliation[obeypunctuation=true]{%
    \institution{The Chinese University of Hong Kong},
    \country{Hong Kong SAR}
}


\begin{abstract}
Smartphone use produces a large history of information across mobile applications. Much of this information remains useful long after the original interaction, even when users do not actively save it. Users may later need to revisit this information, or mobile agents can draw on past interactions to assist with future tasks. However, efficiently constructing and retrieving this growing history on resource-constrained smartphones remains challenging. Existing methods typically require precomputing and storing embeddings for all this information, incurring substantial costs on resource-constrained devices. 
In this paper, we present DevMem, the first on-device personal memory system that supports fast memory construction and accurate retrieval over the full history of mobile screen records without the high cost of pre-encoding every record. Our key insight is that screen records collected
during the same user task often share similar content, allowing a few representative records to guide retrieval of others. Specifically, during offline memory construction, DevMem encodes only representative records and links
them to related unencoded records, supporting selective semantic
retrieval over the full history. We evaluate DevMem on both a large-scale public dataset and real-world smartphone histories with on-device experiments conducted on three commercial smartphones. Results show that DevMem improves the rate of retrieving all required evidence within the top 10 records by 8.0\% and answer accuracy by 10.0\% over the strongest baseline, while reducing the computational cost of memory construction by 89.6\% and storage requirements by 71.0\% compared with conventional full-encoding retrieval.
\end{abstract}

\maketitle

\section{Introduction}
\label{sec:introduction}

\begin{figure}[t]
    \centering
    \includegraphics[width=\columnwidth]
        {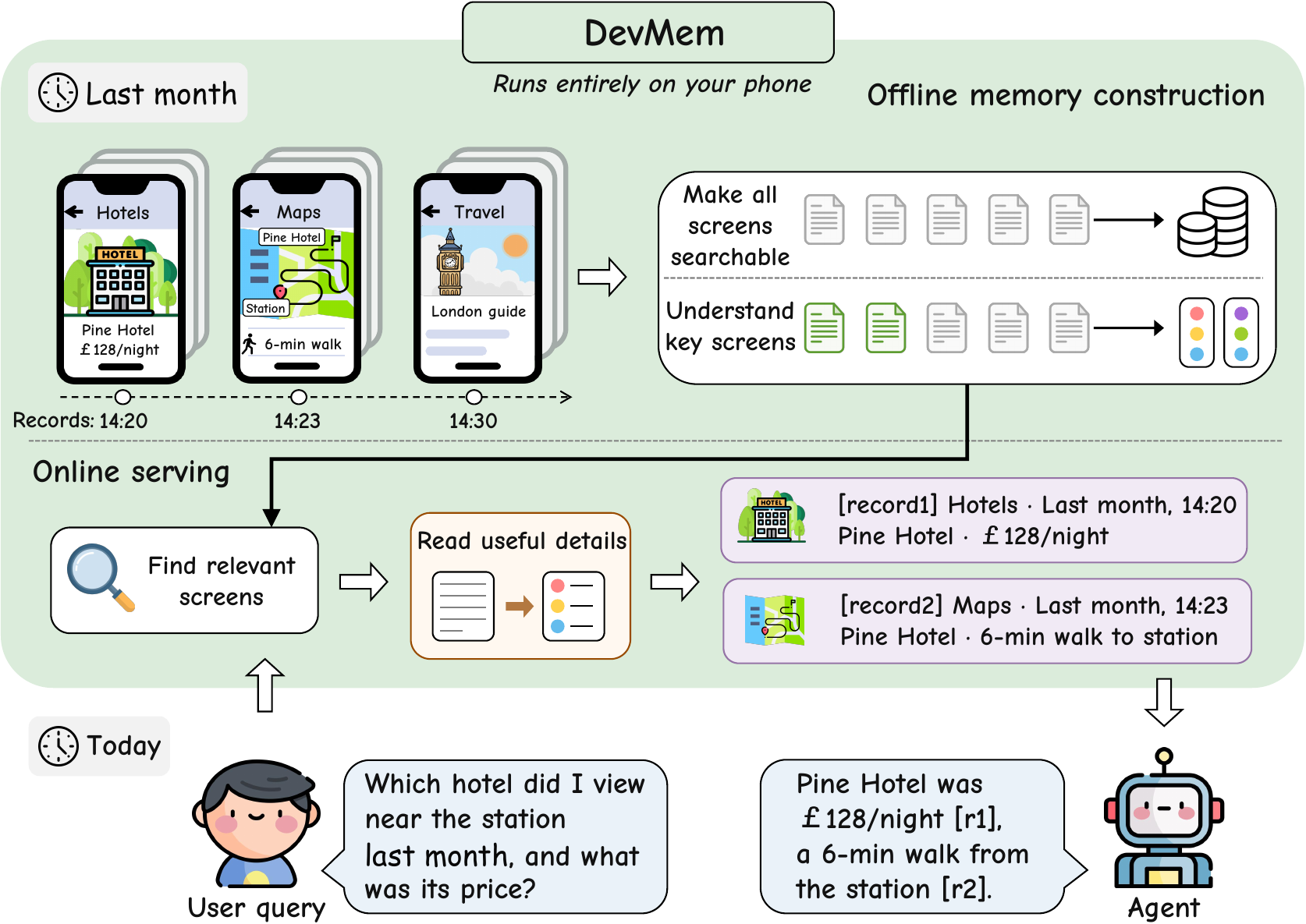}
    \caption{An example of DevMem in use.
    A user asks about a hotel viewed last month.
    DevMem uses records from hotel and map apps to answer
    with the hotel's price and distance from the station,
    citing both records.}
    \label{fig:application}
    \Description{A user asks about a hotel viewed last month.
    DevMem retrieves hotel and map records containing its
    price and walking distance to the station, then provides
    an answer citing both records.}
\end{figure}

Everyday smartphone use generates a growing history of information across mobile applications~\cite{reviewsorg2025phone}. Activities such as shopping, travel planning, and payments generate booking confirmations, receipts, and transaction details that may remain useful long after the original interaction. Users may later need to retrieve previously viewed information or track how it changes over time. Meanwhile, mobile agents empowered by large language models (LLMs) are increasingly capable of operating applications on behalf of users, requiring access to screen history to understand users' preferences and past behaviors~\cite{liu2025beyond,xu2025amem,openclaw,basedhardwareomi}. Fig.~\ref{fig:application} illustrates a representative scenario of retrieving a previously observed hotel price.

\begin{figure}[!t]
    \centering
    \includegraphics[width=\columnwidth]{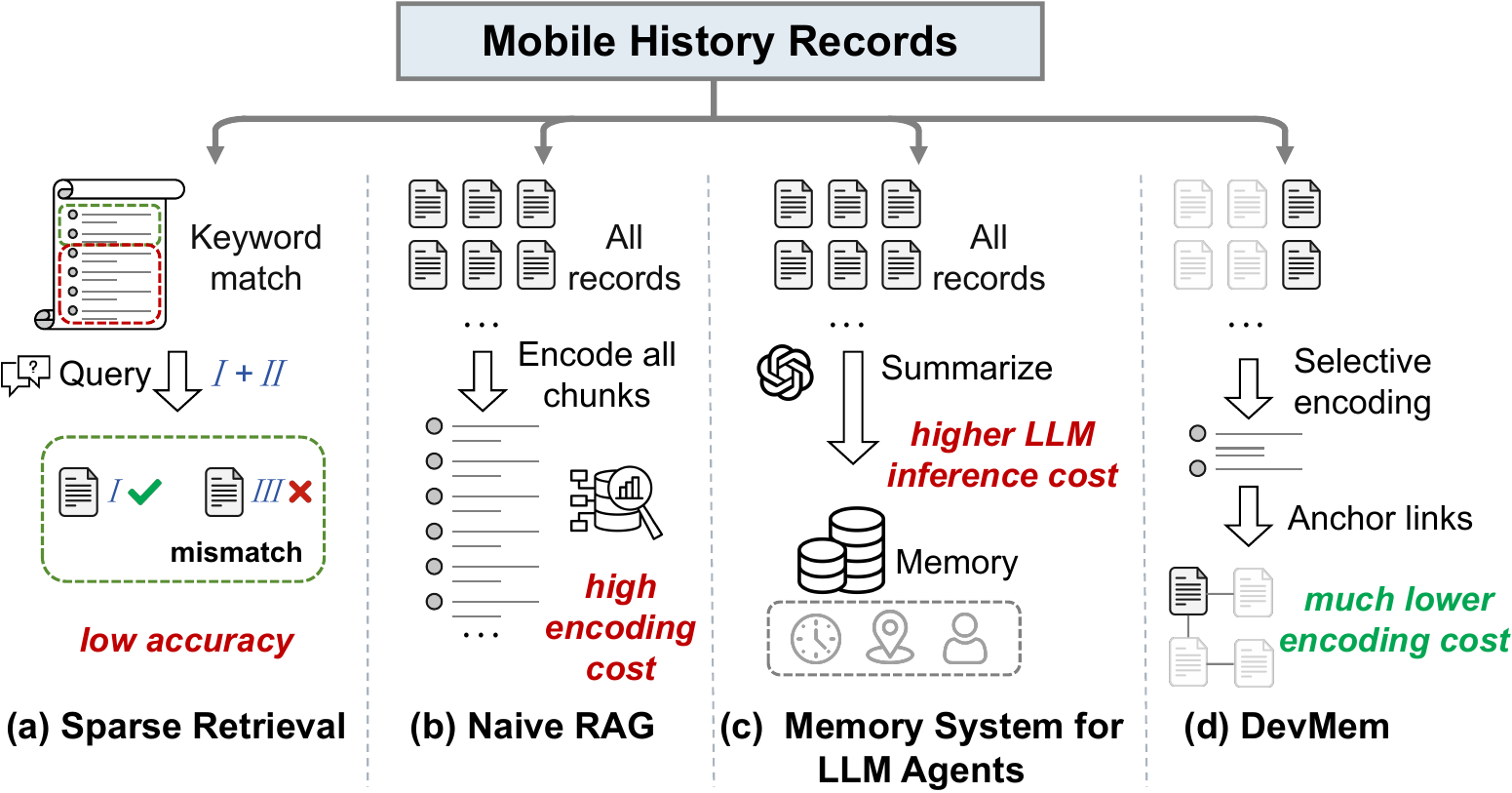}
    \caption{Existing approaches to retrieving mobile screen
    records. (a) Sparse retrieval may miss relevant records
    when queries use different wording.
    (b) Naive RAG encodes all text chunks.
    (c) Memory systems for LLM agents use LLMs to extract and
    summarize information into memory.
    (d) DevMem selectively encodes semantic anchors
and links them to related records.}
    \label{fig:overview_comparison}
\end{figure}

To support such needs, recent studies have explored memory systems that retain information from past interactions~\cite{zhang2026benchmarking}.
A number of existing personal memory services~\cite{mem0platform,zepcloud}
need to transmit all screenshots to the cloud for storage and computation, raising significant privacy concerns and service costs.
Hence, managing personal memory on mobile devices is desirable. Sparse retrieval methods, such as Best Matching 25 (BM25), retrieve
records by matching query terms with record text.
However, they may miss relevant records when queries use
different wording~\cite{robertson2009probabilistic,karpukhin2020dpr}. Dense retrieval approaches, commonly used in retrieval-augmented
generation (RAG)~\cite{lewis2020rag}, address semantic search by encoding records into embeddings, but continuously generating and storing embeddings for all records introduces substantial computation and storage costs. Moreover, embedding-based retrieval may be insufficient for queries that require combining information across multiple historical interactions. Memory systems for LLM agents~\cite{xu2025amem,li2025memos,chhikara2025mem0} organize historical information through summarization or extraction using LLMs. However, running LLM inference locally on mobile devices introduces substantial computation and memory costs~\cite{liu2024mobilellm,xue2024powerinfer2}, and summarizing records may not preserve all details from the original records. Fig.~\ref{fig:overview_comparison} illustrates these
limitations and contrasts existing approaches
with DevMem. These limitations motivate the design of a personal memory system on smartphones that maintains access to historical information while keeping memory construction and storage costs low.

To address this challenge, our key idea is to exploit semantic similarity within interaction traces to reduce memory indexing costs. An interaction trace contains
the screen records collected while a user attempts
a single task. Our measurements show that screen records within the same interaction trace are more semantically similar than those from different traces. This finding
motivates encoding representative records within
each trace as semantic anchors. When an anchor is
retrieved, it can help locate related unencoded
records in the same trace. This reduces the need
to compute and store an embedding for every record,
while allowing semantic retrieval to reach records
that have not been encoded. This design thus reduces the computation and storage costs of memory construction while still supporting semantic retrieval over the full history.

Motivated by this finding, we design DevMem,
an on-device personal memory system for smartphones. Fig.~\ref{fig:application} illustrates how a mobile agent can retrieve information from historical screen records to support a new user request. 
Unlike existing systems~\cite{lewis2020rag,seemakhupt2024edgerag,fan2026minirag,zhuang2026linearrag}, DevMem selectively encodes representative content, reducing embedding computation at write time while supporting semantic retrieval over all stored records. The system consists of three components: selective semantic indexing, query-adaptive semantic retrieval, and source-aware evidence selection. First, selective semantic indexing maintains a
lexical index over all stored records, and
pre-encodes only selected representative passages.
The resulting embeddings serve as semantic anchors,
which are linked to related records to support
retrieval without pre-encoding the entire history. 
Second, query-adaptive semantic retrieval combines lexical and anchor-guided search with on-demand encoding to improve semantic matching while keeping query-time computation within a fixed budget.
Third, source-aware evidence selection integrates results from different retrieval paths and selects records based on relevance and information coverage, providing more complete evidence for queries requiring information from multiple traces. 

We implement DevMem and evaluate its performance using 2,000 queries covering four types, derived from a public mobile interaction dataset containing 221,314 screen records across 506 mobile applications from 83 users. We further deploy DevMem on three commercial smartphones and evaluate its on-device performance using a real-world dataset collected from three users, comprising 1,497 screen records and 131 queries generated from these records.

The contributions of this paper are summarized as follows:

\begin{itemize}
    \item We propose DevMem,  the first on-device personal memory system for
    smartphones that supports accurate retrieval over the full
    history of screen interactions. DevMem performs memory construction
    and retrieval locally on resource-constrained
    mobile devices.

    \item We design a selective semantic indexing approach
that encodes representative passages as semantic
anchors, reducing computation and storage costs
while supporting semantic retrieval over the
full history.

    \item We develop a query-adaptive semantic retrieval
approach with source-aware evidence selection to
retrieve relevant and complementary records from
past interactions to support accurate answers.

    \item Evaluations on the public dataset show that DevMem improves complete evidence retrieval and answer accuracy by 8.0\% and 10.0\% over the strongest baseline, respectively, while reducing memory construction cost by 89.6\% and storage by 71.0\% relative to full-encoding retrieval. On-device evaluations using self-collected data show a $3.0$--$5.8\times$ memory construction speedup over the fastest baseline on each device.
\end{itemize}

\section{Related Work}
\label{sec:related-work}

\subsection{Sparse Retrieval}
Traditional sparse retrieval methods, such as Term Frequency–Inverse Document Frequency (TF-IDF)~\cite{salton1988term} and BM25~\cite{robertson2009probabilistic}, rank documents based on lexical overlap between queries and documents. TF-IDF weights terms based on their frequency and inverse document frequency, while BM25 incorporates term frequency saturation and document length normalization. These methods typically use inverted indexes to enable efficient retrieval without requiring dense document embeddings~\cite{formal2021splade}. Although widely used in traditional document retrieval, these methods rely heavily on lexical overlap and thus suffer from vocabulary mismatch, particularly when queries and relevant documents use different expressions~\cite{karpukhin2020dpr}. 
In our setting, this limitation can make it difficult to retrieve previously viewed information when users describe it using terms that do not appear in the original screen text.

\subsection{Retrieval-Augmented Generation}
Unlike sparse retrieval, dense retrieval represents queries and documents as dense vectors. These vectors are used to build vector indexes for similarity search~\cite{malkov2020hnsw,jegou2011pq,subramanya2019diskann}. This enables semantic matching beyond lexical overlap~\cite{khattab2020colbert}. Dense retrieval is widely used in RAG to retrieve external knowledge for language-model generation \cite{lewis2020rag}.
Prior research has explored knowledge organization through hierarchical summaries in RAPTOR \cite{sarthi2024raptor} and graph-based representations \cite{edge2024graphrag,gutierrez2024hipporag} in LightRAG \cite{guo2025lightrag} and MiniRAG \cite{fan2026minirag}, as well as retrieval and generation control in Adaptive-RAG \cite{jeong2024adaptive} and Self-RAG \cite{asai2024selfrag}. LinearRAG~\cite{zhuang2026linearrag} constructs a graph
of entities, sentences, and passages using lightweight
entity extraction and semantic linking, without LLM-based
relation extraction.
Similar retrieval techniques have also been adopted in personal memory systems. Microsoft Recall \cite{microsoft2025recall} captures screen snapshots and builds a local semantic index to support natural-language search, while Screenpipe \cite{screenpipe} uses optical character recognition (OCR) and speech recognition to index previously viewed and heard content. These systems mainly target desktop environments or rely on cloud-backed processing, making them less suitable for resource-constrained mobile devices with continuously growing personal histories.
However, existing retrieval methods face challenges in on-device personal memory scenarios. Dense retrieval requires continuously encoding all records into embeddings and maintaining corresponding vector indexes, which introduces substantial computation, energy, and storage costs on resource-constrained mobile devices. LEANN shows that vector indexing may require $1.5\times$--$7\times$ the storage of raw data~\cite{wang2025leann}. EdgeRAG ~\cite{seemakhupt2024edgerag} reduces vector storage by pruning precomputed embeddings, but still encodes all chunks during index construction and introduces additional computation overhead during both indexing and retrieval.

\subsection{Memory Systems for LLM Agents}

Conventional RAG systems primarily focus on retrieving
relevant information from indexed knowledge sources
at query time. In contrast, agent memory systems
also consider how historical information is retained,
organized, and updated across successive interactions.
LLM agent memory systems often summarize past interactions
and organize historical information into structured memories
to support retrieval and reuse in subsequent tasks \cite{park2023generative,zhong2024memorybank,shinn2023reflexion}. MemGPT \cite{packer2023memgpt} manages information between active context and external memory, while A-Mem \cite{xu2025amem}, Mem0 \cite{chhikara2025mem0}, and Zep \cite{rasmussen2025zep} organize extracted information and memory relations. MIRIX \cite{wang2025mirix} and MemOS \cite{li2025memos} further extend memory organization and management.
Methods such as A-Mem and Mem0 use LLMs to extract, summarize, or consolidate information into structured memories. However, continuously processing incoming records introduces repeated inference costs, making continuous local LLM inference challenging on resource-constrained mobile devices. Moreover, the extracted representations may not preserve all details from original observations.

\section{Preliminaries and Motivation}

\subsection{Preliminaries}

\label{sec:problem-formulation}
On-device personal memory enables
users and mobile agents to retrieve information
from past mobile interactions~\cite{microsoft2025recall}. For example, a user
asks, ``What was the title of the London travel
guide I read on Trip yesterday?'' The system is able to retrieve
the relevant screen records to recover the title.
In another scenario, a user uses a mobile agent for a booking task,
``Find the hotel closest to the national conference center among
those I ever browsed across different apps.''
To answer this request, the agent must access information about all the hotels the user
previously viewed across different apps.

To complete these tasks, the system works with screen records collected
during mobile application use~\cite{yang2026fingertip,rawles2023aitw,deng2024mobilebench}.
A user's mobile \textbf{interaction history} consists of multiple
interaction traces, each corresponding to a task attempted
by the user.
Each \textbf{interaction trace} is a time-ordered sequence of
screen records collected during that task.
The complete interaction history is represented as
$R=\{r_i=(x_i,m_i)\}_{i=1}^{N}$, where $N$ is
the total number of screen records across all traces.
Each \textbf{screen record} $r_i$ contains text $x_i$ extracted
from the screen's accessibility tree and screenshot OCR,
and metadata $m_i$ recording its observation time,
source application, and interaction trace identifier.
During continuous use, the system identifies trace
boundaries using inactivity intervals and changes
in screen content, with application transitions
as additional signals. 
Given a natural-language query $q$, the system retrieves a set of records $E(q)\subseteq R$
that together contain the information needed
to answer it. These records may come from one
or several interaction traces. Each retrieved
record retains its observation time and provenance
so that the answer can distinguish when and where
the information was observed.

However, due to the limited computational and
storage resources of smartphones, an on-device
personal memory system should support retrieval
over the full interaction history with low
memory construction and storage costs, while
keeping query-time computation within a low budget.

\begin{figure}[!t]
    \centering
    \includegraphics[width=0.9\columnwidth]{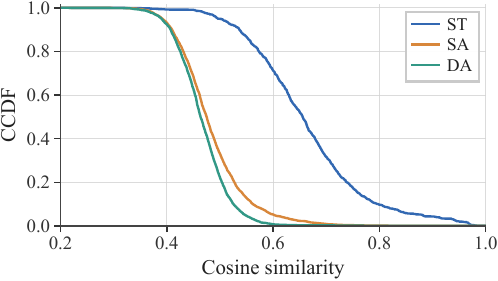}
    \caption{
Complementary cumulative distribution functions (CCDFs) of mean similarities for ST (same trace, blue curve), SA (same application and user but different traces, orange curve), and DA (different applications, green curve).
    }
    \label{fig:trace_similarity}
\end{figure}

\begin{figure*}[!t]
    \centering
    \includegraphics[width=0.9\textwidth]{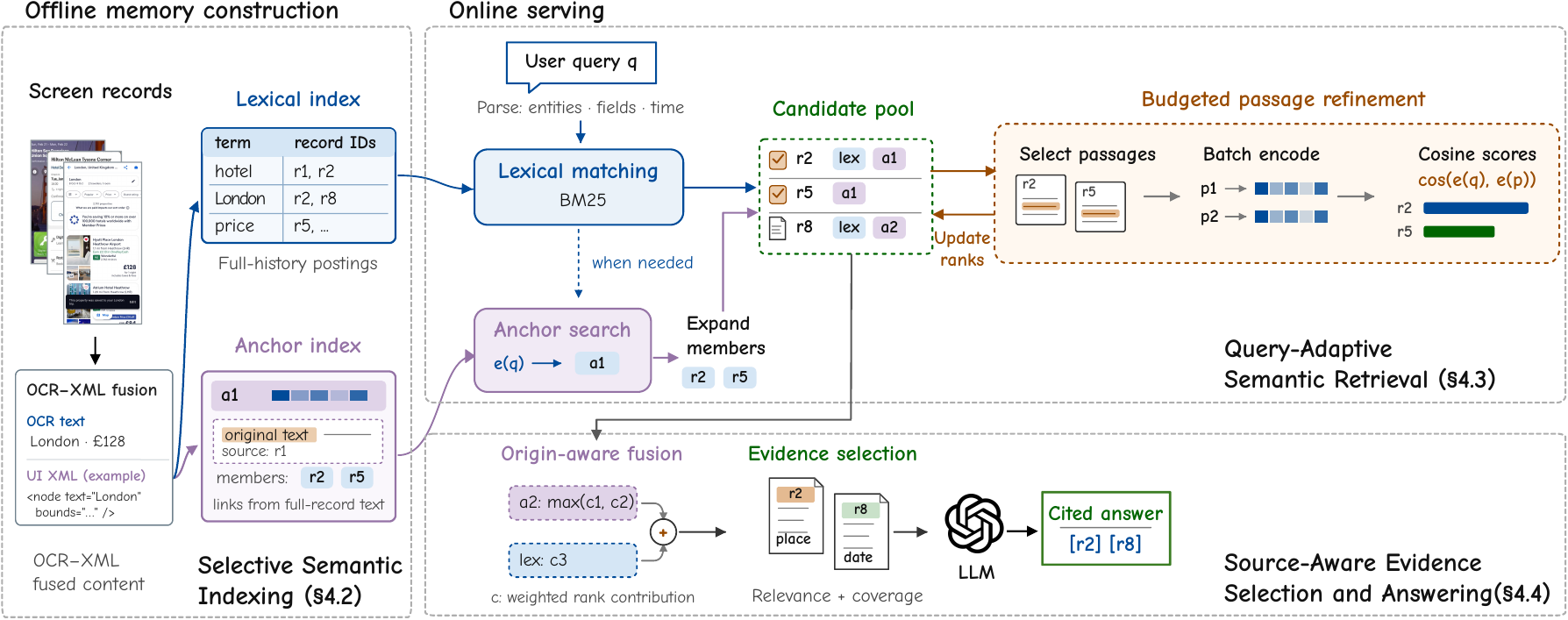}
    \caption{Overview of DevMem. During offline memory construction, the system builds a full-history lexical index, selectively encodes semantic anchors, and establishes anchor–member links. At query time, query-adaptive retrieval and budgeted semantic refinement identify relevant candidates. Source-aware evidence selection then selects complementary records, which support answer generation with record-level citations. 
    }
    \label{fig:system_architecture}
\end{figure*}

\subsection{A Motivation Study}
To support on-device personal memory, the system
must retrieve relevant information from the large
number of screen records continuously generated
during daily phone use. For example, with five hours of daily phone use, capturing one
screen every two seconds would produce about 9$k$
records per day, or 270$k$ over 30 days. Encoding every incoming record
and updating a semantic index in real time would
require sustained on-device computation and
continuous growth in embedding storage.
This motivates reducing the amount of encoding
performed as records arrive. Naively encoding only a subset of records reduces computation but leaves the remaining records outside the semantic index.
However, we find that records within the same interaction trace exhibit high semantic similarity, suggesting that retrieving an encoded record could help locate related unencoded records from the same trace. 
We compare three settings: same trace (ST),
same application and user, but different traces (SA),
and different applications, with no restriction
on the user (DA). ST measures similarity among records from
the same task. SA serves as a control to check whether
high within-trace similarity is simply due to shared
UI structures and repeated text within the same app.
DA provides a reference for similarity across applications.
We use screen records from
FingerTip-20K~\cite{yang2026fingertip}, a dataset that provides screenshots and accessibility
trees collected as users perform everyday tasks on
Android devices.
We first remove duplicate screen records from the
20$k$ interaction traces. After deduplication,
18,851 traces contain at least two valid records,
allowing us to measure similarity between records
within each trace. We randomly select 1,000 of these
traces without replacement for analysis.
We extract text from each record's XML accessibility
tree and encode it independently using an
INT8-quantized BGE-small-zh-v1.5
model~\cite{baai2023bgesmall}.
For ST, we compute the mean cosine similarity over
all pairs of distinct records within each trace.
For SA and DA, we uniformly sample 3,000 trace pairs
per setting without replacement. For each trace
pair, we average cosine similarity over all
cross-trace record pairs, with one record from
each trace.

Fig.~\ref{fig:trace_similarity} plots the
complementary cumulative distribution function
(CCDF), which shows the fraction
of traces or trace pairs whose mean similarity
exceeds a given threshold.
As shown in Fig.~\ref{fig:trace_similarity},
the ST distribution shifts toward higher similarity
values than SA and DA.
Records within the same trace are thus more
semantically similar than records from different traces.
This suggests that
a few encoded records can guide retrieval of related
unencoded records, reducing the need to pre-encode
every record.
Based on this finding, we design DevMem to selectively
encode representative records within each trace as semantic anchors for
retrieving related unencoded records, as described
in Sec.~\ref{sec:system-design}.

\section{System Design}
\label{sec:system-design}

\subsection{Overview}

Fig.~\ref{fig:system_architecture} presents the architecture of DevMem. Unlike dense retrieval methods that
pre-encode every record, DevMem combines selective
pre-encoding with query-time encoding to reduce
computation and embedding storage costs while supporting
retrieval over the full history. The system consists of
two stages: offline memory construction and online querying.

\noindent\textbf{Offline memory construction.} Selective semantic indexing builds a lexical index over all records and encodes representative passages as semantic anchors. Anchor–member links connect these anchors to related records, providing retrieval paths to records without precomputed embeddings.

\noindent\textbf{Online querying.}
This stage consists of two steps.
First, query-adaptive semantic retrieval extracts
entities, requested fields, and temporal constraints
from the query. It retrieves candidates through lexical
matching and, when needed, semantic anchor search and
member expansion. Candidate passages are then encoded
in batches within a computation budget.
Query--passage similarity scores refine candidate
rankings and guide subsequent batch selection until
a stopping condition is met.
Second, source-aware evidence selection combines
retrieval scores according to their origins and
selects complementary records that address the
query's information needs. The selected passages
form an evidence bundle that retains record identifiers,
observation times, and provenance. The answering module
generates an answer with supporting record citations
and is instructed to abstain when evidence is insufficient.
The resulting answer is returned to the user or the
requesting mobile agent.

\subsection{Selective Semantic Indexing}
\label{sec:selective-representation}
In offline memory construction, existing semantic retrieval systems typically
pre-encode all records~\cite{karpukhin2020dpr}.
The computation and storage costs pose a challenge
for resource-constrained mobile devices. To reduce these costs, DevMem uses the higher
semantic similarity among records within the same
interaction trace to encode only representative
content. This module processes screen records
from each trace and builds a lexical index over
all records. It encodes representative passages
as semantic anchors and links them to related
unencoded records.

\subsubsection{Compact Screen Representation}
\label{sec:screen-representation}
To build screen records for retrieval, we extract
text and UI structure from each screen.
Android exposes this information through an
accessibility tree, which we store in XML format.
However, the tree may not fully describe the
visible content. For example, UI elements drawn
using Canvas or OpenGL may be absent from the
retrieved view hierarchy
\cite{qian-etal-2024-visual}.
For each OCR block, we compare its position and
text with overlapping XML nodes to avoid
duplicating existing content. Missing text blocks
are inserted into the tree while preserving
the original nodes and attributes.
We use the UI hierarchy and the relative positions of
text blocks to group related text, such as a field label
and its value. We then remove redundant structure and
implementation attributes while keeping these groups
intact.
This order helps preserve local associations
between text fragments.
The resulting compact representation retains
textual values and relevant interface states
for lexical indexing and passage encoding.

\subsubsection{Anchor Selection}
\label{sec:anchor-selection}

\begin{figure}[!t]
  \centering
  \includegraphics[width=\columnwidth]
    {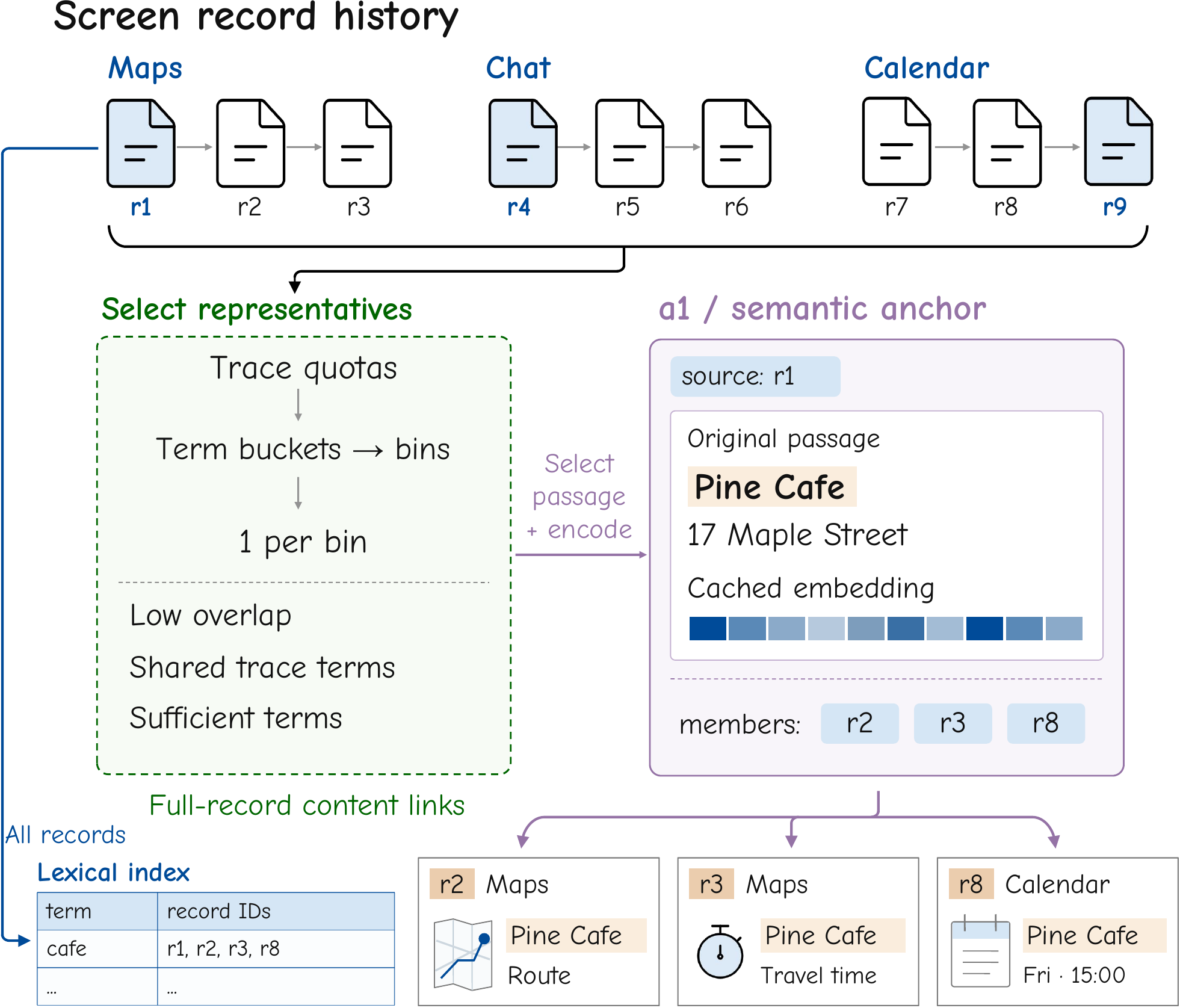}
    \caption{Selective semantic representation. All records
are lexically indexed, while selected passages form
semantic anchors linked to related records across traces.
One anchor and its members are shown in detail.}
  \label{fig:selective-representation}
\end{figure}

After constructing screen representations, we build
a lexical index and identify candidates for semantic
anchor selection, as shown in
Fig.~\ref{fig:selective-representation}.
The lexical index covers all screen records, keeping
every record searchable by its text. For anchor selection,
records with identical normalized screen text share one
representative. Representatives with too few terms after
stopword removal are excluded from the candidate set. This
filtering does not remove the original screen records.

The initial anchor budget is the total number of original
records multiplied by the anchor ratio, rounded up and capped
at the number of candidates. DevMem performs a provisional
selection across all candidates using the word-based grouping
and scoring described below. It then adds one record for each
trace that has usable text but no selected anchor. The resulting
count determines the final anchor budget; no text is encoded
at this stage. DevMem redistributes this budget across traces,
assigning one slot per trace when feasible and allocating the
remaining slots in proportion to each trace's total candidate
text length, measured in encoder tokens. Allocations are capped
by candidate availability, and unused slots are redistributed.
A trace without a candidate representative uses its supplemental
record.

Within each trace, anchor selection balances shared content
and information coverage. Related records may repeat an entity
name while describing different attributes. For example, hotel
pages may share the hotel name but contain different information
about rooms, breakfast, and parking. Shared terms help link
related records to an anchor, whereas selecting highly similar
records spends limited anchor slots on repeated content.
DevMem therefore considers both shared terms within the trace
and differences from already selected records.

To compare records without encoding their text, DevMem
represents each candidate with a term sketch, a bounded set of
distinct normalized terms extracted from its full screen text.
Sketches exclude English stopwords and terms containing digits
to reduce matches caused by coincidentally shared numeric
values. Prices, dates, and other numeric information remain
in the original text for lexical retrieval, passage encoding,
and answering.

DevMem groups candidates within each trace using shared sketch
terms. It counts how many candidate sketches contain each term,
excludes terms found in only one record or in too large a
fraction of records, and prioritizes the less frequent remaining
terms. If none remain, it uses all terms in the record's sketch.
A fixed hash function maps these terms to numerical values,
and the smallest value determines the record's group, called a
bucket. Records using the same term as their grouping key enter
the same bucket, although this does not guarantee semantic
equivalence. Anchor slots are allocated using a combination of
weights proportional to the square root of bucket size and
equal weights across buckets. Larger buckets generally receive
more slots, while smaller buckets retain opportunities for
selection.

Within each bucket, records are sorted by a content fingerprint,
a fixed hash computed from normalized record text. The ordered
records are divided into approximately equal-sized intervals,
called bins, with one bin per allocated anchor slot. Each bin
contributes one record. These intervals provide a reproducible
partition; they do not represent topics or time periods.

Within each bin, DevMem uses a lightweight heuristic score to
balance differences from selected records, shared trace content,
and sufficient text:
\begin{equation}
\label{eq:anchor-selection-score}
S_{\mathrm{anchor}}(r)
= \alpha\bigl(1-D(r)\bigr) + \beta C(r) + \gamma L(r).
\end{equation}

Here, $D(r)$ is the maximum term overlap with recently selected
records in the same bucket, measured as the number of shared
terms divided by the number of distinct terms in their combined
sketches. It is zero when no record has been selected. $C(r)$
is the fraction of sketch terms that also occur in other
candidates within the trace. $L(r)$ is the sketch term count
divided by a preset reference count and capped at one. All
three terms lie in $[0,1]$, and the nonnegative weights control
their relative contributions. DevMem selects the highest-scoring
record in each bin and resolves ties by content fingerprint.
For each selected record, it encodes one length-limited passage
that favors terms occurring in fewer candidate records, with
length normalization to limit the advantage of longer passages.

\subsubsection{Record Linking}
\label{sec:record-linking}

DevMem retrieves related records through content links and
interaction context. Content links connect anchors to records
within the same user's history, including records from other
traces. Exact content matches link directly. Otherwise, DevMem uses less frequent sketch terms to find
candidate anchors and scores each link by
\begin{equation}
\label{eq:membership}
S_{\mathrm{link}}(r,a)=
\frac{\sum_{v\in T_r\cap T_a}\mathrm{f}(v)^{-1/2}}
     {\sum_{v\in T_r}\mathrm{f}(v)^{-1/2}},
\end{equation}
where $T_r$ and $T_a$ are the full-record term sketches of
record $r$ and anchor $a$, respectively. $\mathrm{f}(v)$
counts candidate representatives whose sketches contain
term $v$ within the user's history. The score measures
the weighted fraction of the record's sketch terms covered
by the anchor. Less frequent terms receive greater weight.
Each record retains a limited number of links at or above
a score threshold. Linking uses the full-record sketches, even
though only one passage per anchor is pre-encoded. These links
allow an anchor hit to retrieve additional evidence for
cross-trace comparisons and questions requiring multiple records.

For interaction context, DevMem preserves record order within
each trace and actions attached to individual screen records.
A retrieved anchor or ordinary record can serve as a starting
point for finding neighboring records and accessing relevant
action information. These records need not be preassigned as
anchor members. When content links and context expansion retrieve
the same record, hits are grouped by record identifier, and
subsequent fusion avoids counting the same retrieval origin
repeatedly.

Linking does not merge screen records. Each record retains its
identifier, capture time, and source, even when its text matches
another record or it shares an anchor with others. All records remain searchable, and anchors provide
semantic retrieval paths to related unencoded records.

\subsection{Query-Adaptive Semantic Retrieval}
\label{sec:query-adaptive-retrieval}

Existing dense retrieval methods rely mainly on
precomputed record embeddings
\cite{karpukhin2020dpr,lewis2020rag}.
These embeddings are generated before the query
is known and may not capture the specific details
it asks for. DevMem uses the query to select
candidate passages for on-demand encoding.
This module searches the lexical index and,
when needed, follows semantic anchors to related
records. It then encodes query-relevant passages
in batches within a computation budget.
Query--passage similarity scores update candidate
rankings and guide which records to encode next.
The ranked candidates are passed to evidence selection.

\subsubsection{Query Parsing and Candidate Retrieval}
\label{sec:candidate-retrieval}

For a query \(q\), DevMem uses text-matching rules to
identify target entities and requested fields. Similar to
the rule-based temporal parsing in Hindsight~\cite{hindsight},
it converts recognized time expressions into date ranges.
Expressions that cannot be reliably parsed remain in the
original query for subsequent retrieval.
Only explicit user scope and reliably parsed temporal
constraints restrict the search space. For example, a
specific date range can exclude records outside that range,
whereas an ambiguous expression such as ``a while ago''
remains a retrieval clue without excluding records.
Within this scope, DevMem combines BM25 with exact term
and phrase matching to form the initial candidate pool.
Anchor search is triggered when lexical retrieval confidence
falls below a threshold, requested fields remain unresolved,
or the query contains uncertain temporal conditions or an
explicit request to recall past information. DevMem encodes
the query, retrieves semantically related anchors, and
expands their linked members into the candidate pool.
Each hit retains its retrieval origin so that subsequent
fusion can avoid repeatedly counting the same origin.
Each retrieval route has a result limit to bound expansion.

\subsubsection{On-Demand Passage Encoding}
\label{sec:on-demand-encoding}

Candidate records may contain repeated or weakly relevant
content, making full encoding costly at query time.
DevMem therefore selects one query-relevant passage per
record for possible encoding. It divides record text into
length-limited passages and selects the passage with the
strongest term match to the query and its requested
information. Unlike offline anchor selection, this step
uses the current query to choose the text to encode.
Even with one passage per record, encoding cost can grow
with the number and length of candidates. DevMem therefore
sets per-query limits on processed records, passages,
total tokens, and total bytes, denoted by \(B_R\), \(B_F\),
\(B_T\), and \(B_Y\), respectively. Passages are clipped
before encoding to satisfy these limits. Identical passages
from different records can reuse embeddings but count
separately toward the budgets.

Within these limits, DevMem processes candidates in batches.
Candidates reserved for target entities and retrieval routes
are processed first. For a query comparing two hotels, for example, DevMem first selects relevant records for each hotel to avoid
spending the entire encoding budget on one hotel. When capacity
allows, a batch also includes an exploration candidate
drawn from different positions in the remaining list,
giving lower-ranked records a chance to be encoded.
Other candidates are prioritized by query-term overlap,
additional coverage of query terms or target entities,
and proximity to the target ranking boundary, with an
adjustment for passage length.

After each batch, query--passage cosine similarities update
candidate rankings. DevMem also tracks the query terms and
target entities covered by processed passages and uses this
information to prioritize the next batch.
Encoding stops when a budget is reached or all candidates
have been processed. Early stopping requires a minimum
number of processed records, no pending reserved or
exploration candidates, no remaining passage that adds
uncovered query terms or target entities, and a highest
remaining priority below a threshold.
Processed records form a semantic ranking. Unprocessed records retain their contributions
from BM25, anchor expansion, and other retrieval routes
and remain eligible for evidence selection.

\subsection{Source-Aware Evidence Selection and Answering}
\label{sec:evidence-selection}

Passing all retrieved candidates to the LLM would
increase answer-generation latency, making it
necessary to select a smaller set of supporting records.
However, candidates may repeat the same information
or contain different details needed for an answer.
Selecting by relevance alone can miss required
details~\cite{yang2018hotpotqa,trivedi2022musique}.
DevMem fuses retrieval scores according to their
origins and selects complementary records.
Their passages retain record identifiers, observation
times, and provenance, allowing the LLM to generate
answers with supporting citations.

\subsubsection{Source-Aware Fusion}

A record may be retrieved through multiple paths that share
the same origin. For example, a record may be reached through
both a content link from anchor \(a\) and the neighboring
records of \(a\). Counting both contributions would repeatedly
reward the same origin. DevMem therefore adapts reciprocal
rank fusion~\cite{cormack2009rrf}, retaining the largest
contribution per origin before summing across origins:
\begin{equation}
\label{eq:source-fusion}
S(r)=
\sum_{o\in O(r)}
\max_{h\in H_o(r)}
\frac{w_h}{\kappa+\operatorname{rank}(h)}.
\end{equation}
Here, \(O(r)\) is the set of retrieval origins for record \(r\),
and \(H_o(r)\) contains its hits from origin \(o\).
The channel weight \(w_h\) controls each hit's contribution,
while \(\kappa\) smooths rank differences.
Retrieval origin describes how a record was found,
not its capture time, application, or trace.
The fused score is combined with lexical, field, temporal,
and semantic features to obtain record relevance for
evidence selection.

\subsubsection{Query-Driven Evidence Selection}

DevMem identifies the information requested by the query,
including target entities, entity--field pairs, and textual
clues, and checks which requirements each candidate supports.
For a query asking for two hotels' prices, each hotel--price
pair is a separate requirement. A record containing one
hotel's price cannot replace evidence for the other.
Entities and clues are matched against normalized text.
Field support requires an explicit label and value that
can be associated with the target entity in the same
text segment.

DevMem first selects matching records for named entities
when available, then selects additional records using
relevance and requirement coverage. Let \(U_q\) be the
query's requirements, \(A_r\) the requirements supported
by record \(r\), and \(A_E=\bigcup_{r\in E}A_r\) those
covered by the selected records \(E\). The additional
coverage provided by \(r\) is
\begin{equation}
\label{eq:requirement-coverage}
\Delta_r(E)=
\frac{\sum_{u\in A_r\setminus A_E}w_u}
     {\max\left(1,\sum_{u\in U_q}w_u\right)},
\end{equation}
where \(w_u\geq0\) is the weight of requirement \(u\).
Total coverage $C_q(r)$ uses all requirements in \(A_r\),
whereas \(\Delta_r(E)\) counts only newly covered requirements.

After each selection, DevMem updates the covered requirements
and scores the remaining candidates using relevance, total
coverage, and additional coverage. New field values,
previously unselected traces, and retrieval relationships
also contribute to the score. Queries requesting records
from specific dates use a separate policy based on time-window
and query-term coverage. For example, comparing a hotel's
prices across two visits requires records from both periods.
Selection ends when the record limit is reached or no
candidates remain.

Selected passages are provided to the answering model as
separate evidence blocks within the context budget, retaining
record identifiers, timestamps, and sources.
The model is instructed to answer from this evidence,
cite supporting records, and abstain when evidence is
insufficient~\cite{petroni2021kilt,gao2023alce}.
Retrieval and answering are evaluated separately to
distinguish missing evidence from incorrect use of retrieved
evidence~\cite{es2024ragas,saadfalcon2024ares}.

\section{Evaluation}

\label{sec:evaluation}

\subsection{Experimental Setup}

\label{sec:experimental-setup}

\subsubsection{Dataset}

We evaluate DevMem on the public FingerTip-20K dataset~\cite{yang2026fingertip,yang_fingertip20k_kaggle} and a self-collected dataset detailed as follows.

\textbf{Public Dataset.}
For a larger-scale evaluation, we use FingerTip-20K,
which contains 20,000 interaction episodes and 221,314
screenshots from 83 users across 506 mobile applications.
We treat each episode as one interaction trace.
We use this dataset to compare retrieval and answering
quality, storage, and  computational cost. The FingerTip-20K evaluation
contains 2,000 queries, including 606 exact, 481 fuzzy,
500 temporal, and 413 cross-trace queries.
Exact queries specify entities,
numerical values, or explicit textual clues.
Fuzzy queries describe previously viewed information
using different wording from the source records.
Cross-trace queries require evidence from at least
two interaction traces. Temporal queries require
information about the order of observations or
observations within a specified time range.

\textbf{Self-collected Dataset.} For on-device evaluation, we collect screen records
from three users and retain 1,497 records after deduplication.
We use this dataset to evaluate retrieval and answering
quality, construction time, memory consumption, and
query latency on three commercial smartphones. The self-collected dataset contains 131 queries across four categories,
including 72 exact, 30 fuzzy, 25 temporal, and
4 cross-trace queries.

Across both datasets, each captured screen forms a
separate record with its observation time and trace
identifier.
All methods use the same textual
representation produced by the XML--OCR fusion and
structure-guided preprocessing described in
Section~\ref{sec:screen-representation}. 
Text already present in the accessibility tree is
retained once, while OCR adds text that would otherwise
be missing, such as words inside a promotional image.
Region grouping keeps related text together before
redundant structure is removed. 
All methods use this representation, so the subsequent
comparisons evaluate memory construction and retrieval
under the same screen-text input.

For both datasets, we use DeepSeek V4.1 Flash~\cite{deepseek2026flash}
to generate queries and label their ground-truth evidence
groups, guided by manually written examples.
Queries must be answerable from the original screenshots
and associated XML accessibility trees.
Each evidence group contains screen records that support
the same required information. Retrieving at least one
record from every group provides complete support
for the query. These labels are used only for evaluation,
not for index construction or retrieval. Human reviewers
check every query against the original
screenshots and associated XML accessibility trees,
correcting errors and confirming that each query
is answerable.

\subsubsection{Evaluation Metrics}

We evaluate retrieval at the screen-record level.
Retrieval outputs are mapped to source screen records
and deduplicated while preserving retrieval order.
Complete-evidence recall@$k$ is the percentage of
queries for which the top-$k$ records contain at
least one record from every required evidence group.
In other words, the top-$k$ records must together 
contain all the information needed to answer the query.
We report this metric at
$k \in \{1,5,10,20,50\}$.
Prior RAG evaluation frameworks distinguish
retrieval relevance from answer faithfulness
and answer relevance
\cite{es2024ragas,saadfalcon2024ares}.
We therefore evaluate evidence retrieval
and downstream answer accuracy separately. For answer generation, we provide passages from
the top 10 retrieved records to the answering model,
balancing evidence coverage and generation latency
within the available context budget.

Answer accuracy is the percentage of queries for which the generated answer correctly provides all the information requested by the query. An answer is counted as incorrect if any required information is missing or wrong.
All methods use Qwen3.5-4B as the answering model,
with the same context budget~\cite{qwen2026qwen35}. 
For each query, the reference answer specifies the
required items supported by the annotated evidence.
GPT-6.1 Sol checks the generated answer against these
items~\cite{openai_gpt61sol}, allowing semantically equivalent wording.
An answer receives a score of 1 only if every required
item is correctly provided and the answer contains no
factual errors; otherwise, it receives 0.
For example, a query asking for the prices of two hotels
receives 0 if either price is missing or incorrect.
The final accuracy is the mean score across queries.
Human reviewers verify the automated judgments.
Our focus is on memory construction and retrieval rather than optimizing answer generation.

\subsubsection{Baselines}

We compare six representative methods. NaiveRAG pre-encodes all text chunks
and retrieves them by vector similarity. HybridRAG combines BM25 with naive RAG. MobileRAG~\cite{park2025mobilerag}
uses EcoVector to partition the vector index and load selected
partitions into memory during retrieval. Its Selective Content
Reduction (SCR) method further selects relevant text from
retrieved documents to reduce the answering model's input. LinearRAG~\cite{zhuang2026linearrag} retrieves passages
over an entity--sentence--passage graph using semantic
matching and personalized PageRank. A-Mem~\cite{xu2025amem} uses LLMs to organize memories into
interconnected notes with contextual descriptions, keywords,
and tags. New memories are linked to related notes and can
trigger updates to existing notes. LightMem~\cite{fang2026lightmem} organizes information through
topic-based compression, summarization, and offline memory
consolidation. For answer generation, we adapt A-Mem and LightMem's original prompts to
the benchmark; the remaining methods share one prompt.

\subsubsection{Evaluation Platforms}
\label{sec:evaluation-platforms}
We conduct experiments in two settings.
For the public-dataset evaluation, all methods
run on an edge server equipped with four NVIDIA
GeForce RTX 4080 SUPER GPUs. We use the full
interaction history and 2,000 queries to evaluate
retrieval quality, answer accuracy, storage,
and model computation.
For on-device evaluation, we deploy all methods on
three commercial smartphones. Memory construction, 
retrieval, and evidence selection run
locally on the devices, while answer generation
runs on the edge server.
The evaluated devices include Xiaomi 13 Pro,
OPPO Find N5, and Xiaomi 18 Pro.
Xiaomi 13 Pro and OPPO Find N5 use Snapdragon
8 Gen 2 and Snapdragon 8 Elite, respectively,
both with 12~GB of RAM. Xiaomi 18 Pro uses
Snapdragon 8 Elite Gen 6 with 16~GB of RAM.

\subsubsection{Implementation Settings}
Across DevMem and all baselines, we use INT8-quantized BGE-small-zh-v1.5 as the text encoder for both memory construction and query-time retrieval.
We set the target pre-encoding ratio to 10\% of the
indexed screen records before content deduplication.
Per-trace anchor guarantees increase the final anchor
count to approximately 13.4\% of these records.
The query-time encoding budgets are
$B_R = B_F = 32$, $B_T = 4096$ tokens, and
$B_Y = 16384$ bytes.
These budgets are upper bounds. Queries targeting
specific historical observations encode at most
16 records or skip encoding.
BM25 retrieval returns at most 100 candidates.
We set $\alpha=0.70$, $\beta=0.25$, and $\gamma=0.05$.
Channel weights are 1.6 for entity retrieval,
1.2 for on-demand semantic retrieval,
1.0 for BM25 and semantic anchor retrieval,
0.8 for anchor-member expansion,
and 0.6 for neighboring-record expansion.

\begin{figure}[!t]
  \centering
  \includegraphics[width=\columnwidth]
    {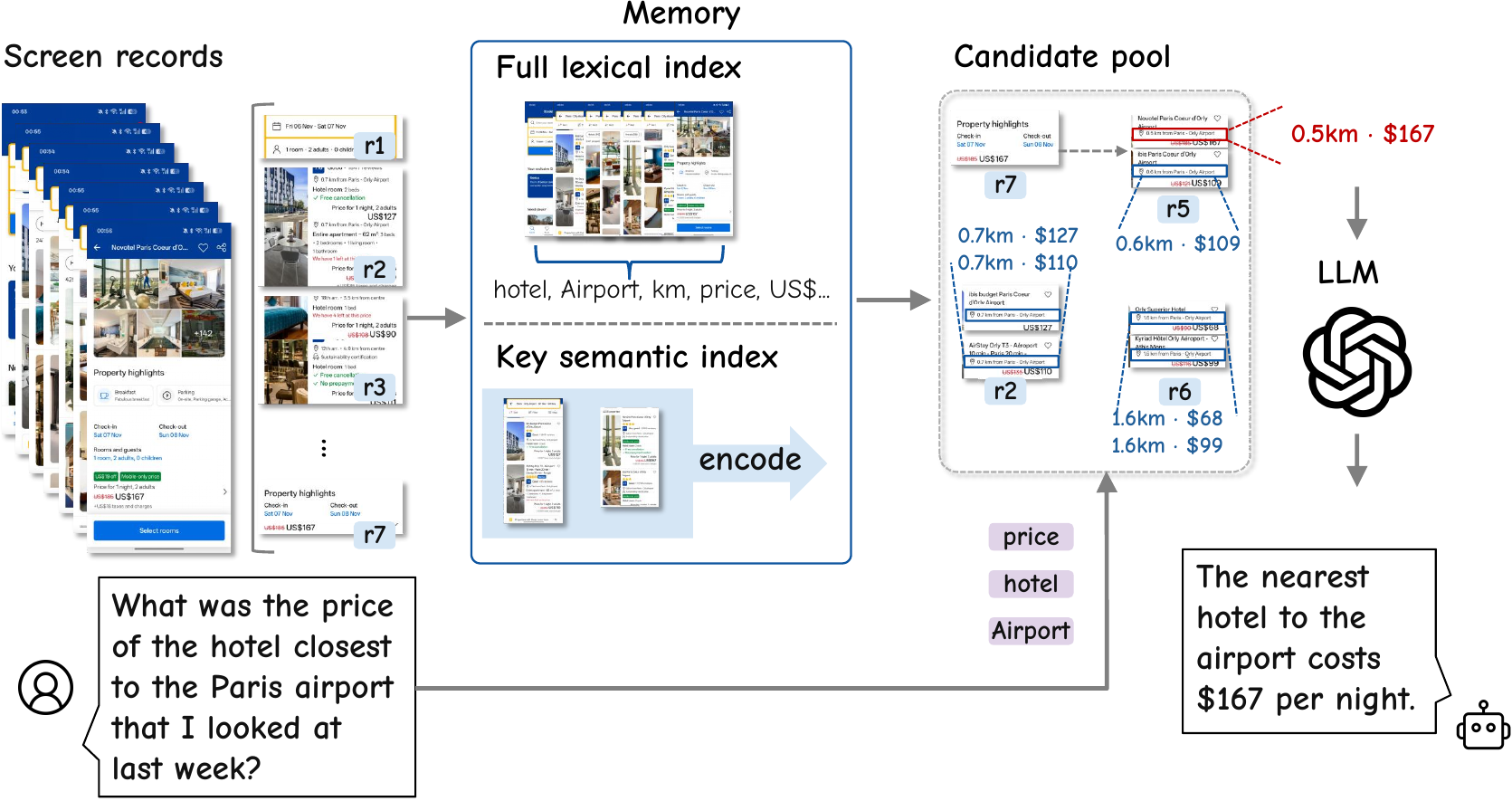}
  \caption{An end-to-end illustration of DevMem for a real query about a previously viewed hotel price.}
  \label{fig:case-study}
\end{figure}

\subsection{An End-to-End Example}

Fig.~\ref{fig:case-study} shows how DevMem uses an
interaction trace we collected to answer the query
``What was the price of the hotel closest to the
Paris airport that I looked at last week?''
During memory construction, DevMem builds a lexical
index over all screen records and encodes selected
records as semantic anchors. At query time, it combines
lexical matching with anchor-guided retrieval to collect
relevant hotel records and encodes query-relevant passages
on demand. From the retrieved candidate records, DevMem selects
passages containing the hotels' distances and prices
and provides them to the answering model as an evidence
bundle. Using this evidence, the model identifies the
closest hotel, 0.5~km from the airport, and reports its
recorded price of \$167 per night.

\begin{figure*}[!htbp]
  \centering
  \includegraphics[width=\textwidth]{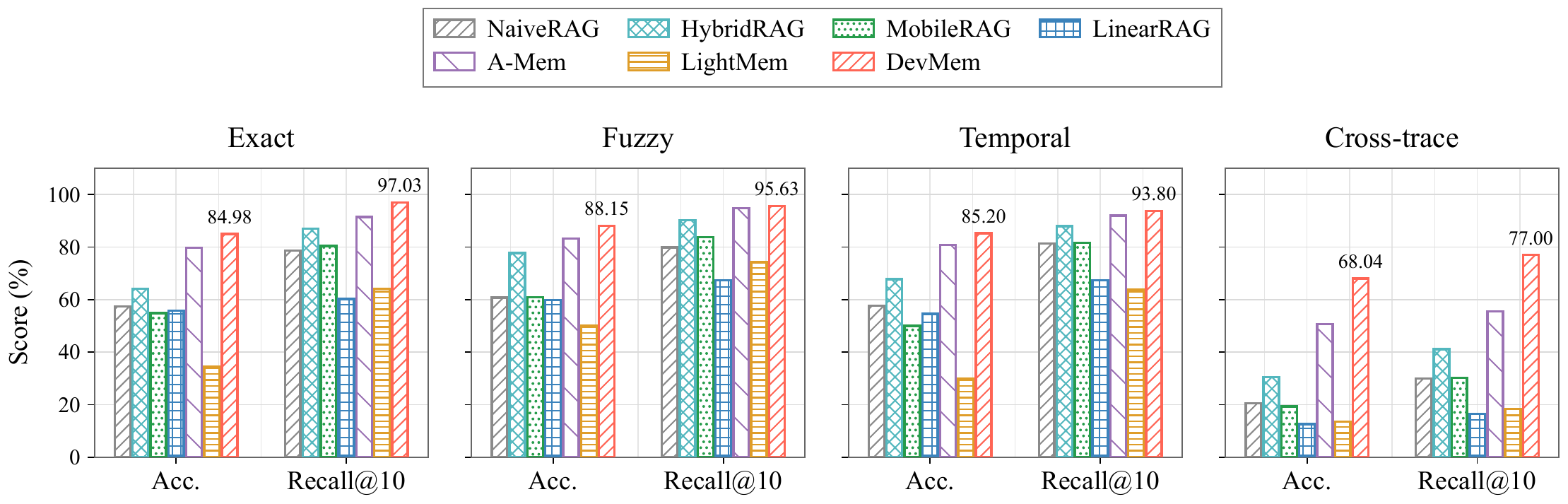}
  \caption{Retrieval and answering quality by query category.
  Acc.\ denotes answer accuracy, and Recall@10 denotes
  complete-evidence recall@10. All values are percentages.
  Labels above bars show the results of DevMem.}
  \label{fig:quality-by-type}
\end{figure*}

\subsection{Overall Performance}

\label{sec:performance}

\begin{table}[!t]
    \centering
    \caption{Retrieval and answering quality on 2,000 queries.
    Acc. is answer accuracy using the top 10 retrieved
    screen records. Recall@$k$ measures the percentage of
    queries for which the top-$k$ records cover every
    required evidence group. All values are percentages.}
    \label{tab:overall-quality}

    \normalsize
    \setlength{\tabcolsep}{2pt}
    \renewcommand{\arraystretch}{1.12}

    \begin{tabular*}{\columnwidth}
        {@{\extracolsep{\fill}}lrrrrrr@{}}
        \toprule
        Method
        & \multicolumn{1}{c}{Acc.\ (\%) $\uparrow$}
        & \multicolumn{5}{c}{Recall@$k$ (\%) $\uparrow$} \\
        \cmidrule(lr){3-7}
        &
        & \multicolumn{1}{c}{@1}
        & \multicolumn{1}{c}{@5}
        & \multicolumn{1}{c}{@10}
        & \multicolumn{1}{c}{@20}
        & \multicolumn{1}{c}{@50} \\
        \midrule
        NaiveRAG
        & 50.65 & 30.40 & 58.05 & 69.60 & 77.85 & 86.45 \\
        HybridRAG
        & 61.40 & 36.20 & 65.85 & 78.55 & 86.00 & 92.45 \\
        MobileRAG
        & 47.75 & 29.55 & 60.05 & 71.15 & 78.65 & 86.15 \\
        LinearRAG
        & 47.55 & 14.50 & 39.65 & 54.70 & 65.75 & 81.15 \\
        A-Mem
        & 74.80 & 40.60 & 74.05 & 84.95 & 90.05 & 94.70 \\
        LightMem
        & 32.80 & 22.40 & 48.55 & 57.05 & 64.45 & 72.50 \\
        \midrule
        \textbf{DevMem}
        & \textbf{82.30}
        & \textbf{46.15}
        & \textbf{83.40}
        & \textbf{91.75}
        & \textbf{93.90}
        & \textbf{96.45} \\
        \bottomrule
    \end{tabular*}
\end{table}

\subsubsection{Retrieval and Answering Quality}

Table~\ref{tab:overall-quality} compares answer accuracy
and complete-evidence recall at different retrieval
depths. DevMem performs best on both answering and
retrieval, exceeding A-Mem, the strongest baseline,
by 7.50 percentage points in answer accuracy and
6.80 points in Recall@10.

Increasing \(k\) improves recall for every method.
However, DevMem's advantage over A-Mem is larger
at \(k=10\) than at \(k=50\), where the gap narrows
to 1.75 percentage points. From \(k=10\) to \(k=50\),
DevMem gains 4.70 points, compared with 9.75 points
for A-Mem. These results show that DevMem retrieves
complete evidence within fewer top-ranked records.
This matters because answer generation uses only
the top 10 records to limit generation latency.

Fig.~\ref{fig:quality-by-type} separates answer accuracy
and complete-evidence recall@10 by query category.
DevMem leads both metrics in all four categories,
showing that its gains extend beyond queries with
explicit matching terms. It also improves retrieval
for fuzzy queries and queries involving temporal
relationships.

The largest recall advantage occurs on cross-trace
queries, where DevMem reaches 77.00\%.
These queries require evidence from multiple
interaction traces. The result supports the use
of anchor--member links and complementary evidence
selection to collect information from different
observations.

DevMem performs well on exact, fuzzy, and temporal
queries, achieving Recall@10 above 93\% in all
three categories. These results show that it can
retrieve relevant records under different query
conditions, including imprecise descriptions and
time constraints. Cross-trace queries remain the
most challenging, with answer accuracy of 68.04\%.
They require retrieving evidence from different
interactions and combining it into a complete
answer, making them more demanding than queries
focused on a single trace.

\subsubsection{System Overhead}
\begin{figure}[!htbp]
    \centering
    \includegraphics[width=0.9\columnwidth]
        {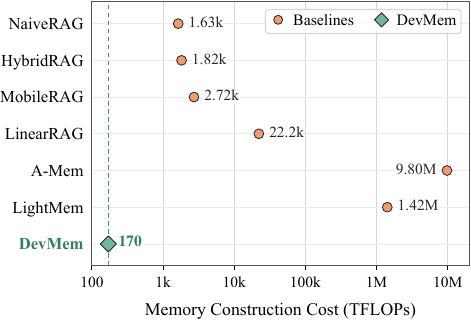}
    \caption{Memory construction cost across methods.
        The horizontal axis is logarithmic.}
    \label{fig:memory-construction-cost}
    \Description{Dot plot comparing seven methods.
        DevMem has the lowest computation cost.}
\end{figure}

We evaluate persistent storage and model computation
during memory construction and query processing.
Construction costs are measured over the full historical
corpus, while query costs are reported per query.
Model computation includes embedding, auxiliary model,
and LLM inference where applicable.
Query-time FLOPs exclude auxiliary named entity recognition (NER) computation,
warmup, and grading.

\noindent\textbf{Memory Construction.}
Fig.~\ref{fig:memory-construction-cost} compares total
model computation during memory construction on a
logarithmic scale. DevMem has the lowest cost,
reducing computation by 89.6\% relative to NaiveRAG.
The differences span several orders of magnitude:
methods that use LLMs during construction incur much
higher costs than methods based mainly on embeddings.

Table~\ref{tab:memory-construction-costs} breaks down
these costs into embedding, auxiliary-model, and LLM
computation. DevMem reduces both the number of encoded
passages and the total number of encoded tokens.
It encodes 93.5\% fewer passage instances than NaiveRAG
and requires no auxiliary-model or LLM inference
during construction.
The breakdown also explains why passage count alone
does not determine computation. MobileRAG encodes
fewer passages than NaiveRAG but processes more tokens
and incurs higher embedding cost. LinearRAG's cost
is dominated by auxiliary-model computation, while
LLM computation dominates A-Mem and LightMem.
DevMem reduces construction cost by limiting the
text sent to the encoder and avoiding these additional
model calls.

\begin{figure*}[!t]
    \centering
    \begin{minipage}[t]{0.32\textwidth}
        \vspace*{6mm}
        \centering
        \includegraphics[width=\linewidth]
            {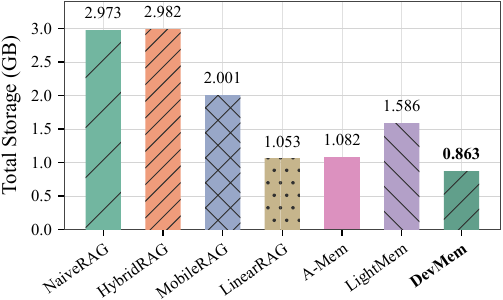}
        \caption{Total storage footprint of different
        methods. Lower is better.}
        \Description{Bar chart comparing seven methods.
        DevMem uses the least storage at 0.863 GB;
        HybridRAG uses the most at 2.982 GB.}
        \label{fig:total-storage}
    \end{minipage}\hfill
    \begin{minipage}[t]{0.32\textwidth}
        \vspace{0pt}
        \centering
        \includegraphics[width=\linewidth]
            {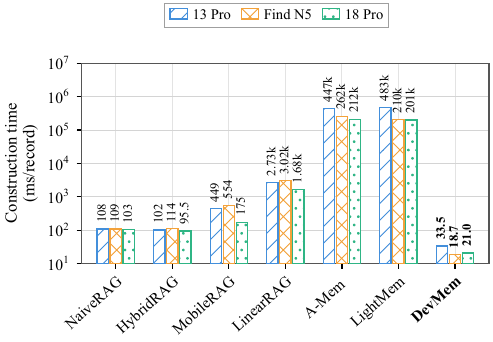}
        \caption{Amortized construction time on
        three mobile devices.}
        \label{fig:construction}
    \end{minipage}\hfill
    \begin{minipage}[t]{0.32\textwidth}
        \vspace{0pt}
        \centering
        \includegraphics[width=\linewidth]
            {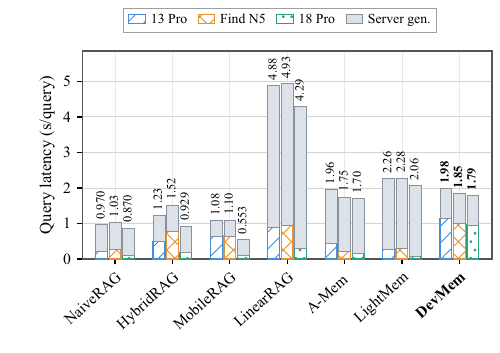}
        \caption{Query latency with mobile
        retrieval and server-side generation.}
        \label{fig:query-latency}
    \end{minipage}
\end{figure*}

Fig.~\ref{fig:total-storage} compares the persistent
storage required by each method. DevMem uses the
least storage, reducing the footprint by 71.0\%
relative to NaiveRAG and by 18.0\% relative to
LinearRAG, the smallest baseline.
The storage ranking differs from the computation
ranking. For example, A-Mem has a relatively small
storage footprint despite its high construction
computation. Compact storage therefore does not
necessarily imply inexpensive construction.
DevMem achieves both by retaining searchable record
text while storing embeddings only for selected
passages. Together, Figs.~\ref{fig:memory-construction-cost}
and~\ref{fig:total-storage} show that selective
pre-encoding reduces both construction computation
and persistent storage.

\begin{figure}[!t]
    \centering
    \includegraphics[width=0.9\columnwidth]
    {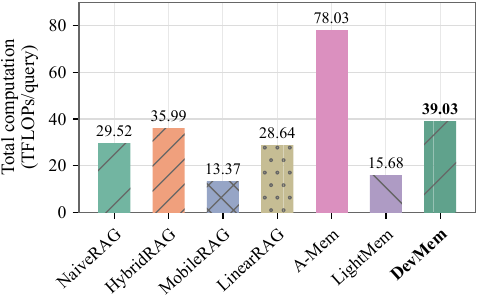}
    \caption{Per-query computational cost on the 2,000-query
    evaluation. Each bar reports the sum of LLM inference and
    embedding computation in TFLOPs. Index construction, warmup,
    grading, and auxiliary NER computation are excluded.}
    \label{fig:query-efficiency}
\end{figure}

\noindent\textbf{Query Processing.} Fig.~\ref{fig:query-efficiency} compares per-query
computation, including passage encoding and answer
generation. DevMem requires 39.03~TFLOPs per query,
approximately 50.0\% less than A-Mem but more than
the other baselines. 
Together with the construction results, this shows
the cost of reducing upfront encoding.
DevMem performs additional semantic processing
when queries arrive and achieves higher retrieval
and answering quality.

\begin{table}[!t]
    \centering
    \caption{Computational costs of memory construction.
    Encoded passages are in thousands (k), and tokens
    are in millions (M). Emb. and Aux. costs are in
    PFLOPs; LLM costs are in TFLOPs. }
    \label{tab:memory-construction-costs}

    \footnotesize
    \setlength{\tabcolsep}{1.4pt}
    \renewcommand{\arraystretch}{1.15}

    \begin{tabular*}{\columnwidth}
        {@{\extracolsep{\fill}}lrrrrr@{}}
        \toprule
        Method
        & \shortstack{Encoded\\passages (k)}
        & \shortstack{Tokens\\(M)}
        & \shortstack{Emb.\\(PFLOPs)}
        & \shortstack{Aux.\\(PFLOPs)}
        & \shortstack{LLM\\(TFLOPs)} \\
        \midrule
        NaiveRAG
        & 452.4 & 62.05 & 1.63 & -- & -- \\
        HybridRAG
        & 453.8 & 68.66 & 1.82 & -- & -- \\
        MobileRAG
        & 212.2 & 93.85 & 2.72 & -- & -- \\
        LinearRAG
        & 282.9 & 90.47 & 1.56 & 20.64 & -- \\
        A-Mem
        & 4,715.6 & 1,695.40 & 48.32 & -- & 9.750M \\
        LightMem
        & 378.1 & 36.67 & 0.97 & 18.67 & 1.400M \\
        \midrule
        \textbf{DevMem}
        & \textbf{29.6}
        & \textbf{6.31}
        & \textbf{0.17}
        & -- & -- \\
        \bottomrule
    \end{tabular*}
\end{table}

\subsection{On-Device Performance}

\begin{table}[!t]
    \centering
    \caption{Retrieval and answering quality on
    131 queries over 1,497 screen records collected
    from three users. All values are percentages.}
    \label{tab:collected-quality}

    \small
    \setlength{\tabcolsep}{5pt}
    \renewcommand{\arraystretch}{1.1}

    \begin{tabular*}{\columnwidth}
        {@{\extracolsep{\fill}}lrr@{}}
        \toprule
        Method
        & \multicolumn{1}{c}{Acc.\ (\%) $\uparrow$}
        & \multicolumn{1}{c}{Recall@10 (\%) $\uparrow$} \\
        \midrule
        NaiveRAG  & 67.94 & 87.79 \\
        HybridRAG & 69.47 & 93.89 \\
        MobileRAG & 46.56 & 90.08 \\
        LinearRAG & 72.52 & 87.02 \\
        A-Mem     & 72.52 & 91.60 \\
        LightMem  & 16.03 & 28.24 \\
        \midrule
        \textbf{DevMem} & \textbf{83.21} & \textbf{94.66} \\
        \bottomrule
    \end{tabular*}
\end{table}
We evaluate memory construction and query processing
on three smartphones using 1,497 self-collected
screen records. All methods build their memory
entirely on each device. On each device, we use the same
quantization settings, thread configurations, and
warmup procedures across methods for a fair comparison. Construction time includes content processing,
representation construction, and index writes,
normalized per screen record. Memory consumption
is measured using resident set size (RSS).

Table~\ref{tab:collected-quality} evaluates retrieval
and answering quality on the collected mobile
histories. DevMem achieves the highest accuracy
and Recall@10, consistent with the results on
FingerTip-20K. DevMem achieves an answer accuracy of
83.21\% and a Recall@10 of 94.66\%. The larger share of exact queries
and smaller share of cross-trace queries help
explain the higher overall scores in this setting.

\begin{table}[!t]
    \centering
    \caption{Construction memory consumption on three
    mobile devices. Values are mean / peak RSS in GB.
    }
    \label{tab:construction-memory}

    \small
    \setlength{\tabcolsep}{3pt}
    \renewcommand{\arraystretch}{1.15}

    \begin{tabular*}{\columnwidth}
        {@{\extracolsep{\fill}}lccc@{}}
        \toprule
        Method
        & \shortstack{Xiaomi\\13 Pro}
        & \shortstack{OPPO\\Find N5}
        & \shortstack{Xiaomi\\18 Pro} \\
        \midrule
        NaiveRAG
        & 1.38 / 1.49
        & 1.36 / 1.48
        & 1.32 / 1.41 \\
        HybridRAG
        & 1.40 / 1.51
        & 1.36 / 1.48
        & 1.35 / 1.46 \\
        MobileRAG
        & 1.22 / 1.50
        & 1.26 / 1.53
        & 1.02 / 1.37 \\
        LinearRAG
        & 2.50 / 3.28
        & 2.07 / 2.86
        & 1.91 / 3.26 \\
        A-Mem
        & 3.45 / 4.68
        & 3.49 / 4.46
        & 3.53 / 4.90 \\
        LightMem
        & 4.48 / 5.65
        & 3.69 / 4.97
        & 4.75 / 5.94 \\
        \midrule
        \textbf{DevMem}
        & \textbf{0.62 / 0.86}
        & \textbf{0.61 / 0.83}
        & \textbf{0.62 / 0.87} \\
        \bottomrule
    \end{tabular*}
\end{table}

Fig.~\ref{fig:construction} compares construction
time across three mobile devices. DevMem requires
18.7--33.5~ms per screen record and is faster than
NaiveRAG, HybridRAG, MobileRAG, and LinearRAG on
every device. DevMem achieves a $3.0$--$5.8\times$ speedup in memory construction.
Absolute time varies across devices, but the
advantage of selective pre-encoding remains.
This consistency shows that the reduction in
construction computation translates into shorter
processing time on different mobile devices.
It reduces the work required when new screen
records are added to the history.

Table~\ref{tab:construction-memory} reports mean and
peak RSS during construction. DevMem has the lowest
values on all three devices, with mean RSS around
0.61--0.62~GB and peak RSS below 0.88~GB.
Its peak RSS is 36.5\%--43.9\% lower than the most
memory-efficient baseline on each device.
The low mean RSS indicates lower memory use
throughout construction, while the low peak RSS
limits the maximum demand on device memory.
The small variation across devices also shows
that the memory advantage is consistent across
the tested platforms. Together with the construction
time results, this demonstrates that DevMem reduces
both processing time and runtime memory use.

Fig.~\ref{fig:query-latency} separates query latency
into mobile retrieval and server-side answer
generation. DevMem's total latency is approximately
1.98~s, 1.85~s, and 1.79~s on Xiaomi 13 Pro,
OPPO Find N5, and Xiaomi 18 Pro, respectively.
Together with the quality and construction
results, this shows that DevMem improves retrieval
and answering quality and reduces memory
construction costs while keeping total query
latency below two seconds on the tested devices.
We measure retrieval and answer-generation
latency in actual runs. The reported total
latency includes network overhead.

\subsection{Ablation Studies and Sensitivity Analysis}
\subsubsection{Ablation Results for On-Demand Passage Encoding}
In Figs.~\ref{fig:ondemand-ablation}
and~\ref{fig:reranking-ablation},
E, F, T, and C denote exact, fuzzy, temporal,
and cross-trace queries, respectively.
All denotes the overall result across all queries.

Fig.~\ref{fig:ondemand-ablation} compares DevMem with a variant that disables
on-demand passage encoding while retaining pre-encoded
anchors and query embeddings. Overall Recall@10 drops
from 91.75\% to 67.55\%, a decrease of 24.20 percentage
points. Performance decreases across all four categories.
Fuzzy queries show the largest drop, from 95.63\% to
59.04\%, or 36.59 percentage points. This result supports
encoding candidate passages at query time to assess
relevance when queries and records use different wording.
Recall@10 also drops by 22.80 and 24.46 percentage points
on temporal and cross-trace queries, respectively,
showing that on-demand encoding helps retrieve the
complete evidence needed for these queries.

\subsubsection{Ablation Results for Query-Driven Evidence Selection.}
\begin{figure}[t]
    \centering
    \begin{minipage}[t]{0.48\columnwidth}
        \vspace{0pt}\centering
        \includegraphics[width=\linewidth]{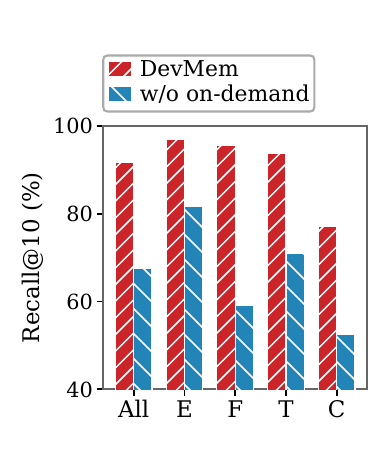}
        \caption{Ablation results for on-demand passage encoding.}
        \label{fig:ondemand-ablation}
    \end{minipage}\hfill
    \begin{minipage}[t]{0.48\columnwidth}
        \vspace{0pt}\centering
        \includegraphics[width=\linewidth]{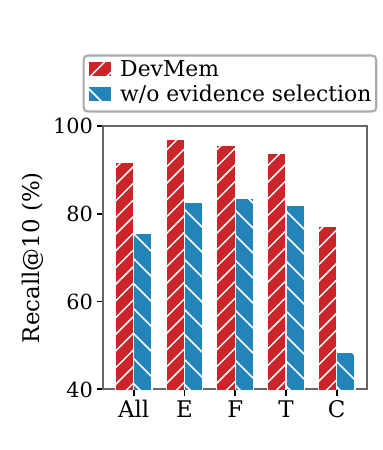}
        \caption{Ablation results for evidence selection.}
        \label{fig:reranking-ablation}
    \end{minipage}
\end{figure}

Fig.~\ref{fig:reranking-ablation} evaluates DevMem without query-driven evidence
selection. Overall Recall@10 drops from 91.75\% to
75.55\%, a decrease of 16.20 percentage points, with
lower recall across all four categories.
Cross-trace queries show the largest drop, from 77.00\%
to 48.43\%, or 28.57 percentage points. These queries
require evidence from multiple interaction traces.
The result supports selecting records based on both
relevance and coverage of the query's information
requirements within the top-10 limit.
Together, the two ablations show that on-demand passage
encoding and query-driven evidence selection both
contribute to complete-evidence retrieval.

\begin{figure}[t]
    \centering
    \includegraphics[width=\columnwidth]
        {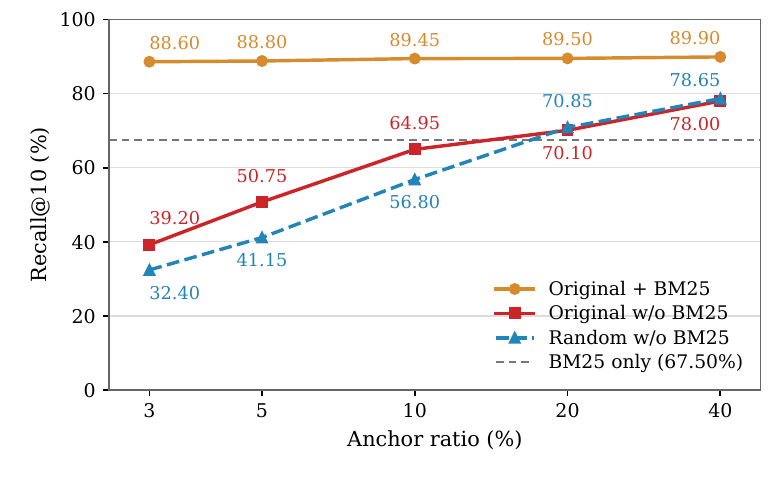}
    \caption{Recall@10 at different anchor ratios using
    DevMem's anchor selection and random selection,
    with or without BM25. The dashed line shows the
    BM25-only baseline.}
    \label{fig:anchor-ratio}
\end{figure}

\subsubsection{Impact of Anchor Ratio and Selection}

Fig.~\ref{fig:anchor-ratio} examines how the anchor ratio
affects Recall@10 with different selection strategies and
with or without BM25. To control the anchor ratio, we allocate anchors
by trace token counts without per-trace guarantees.
Other settings match DevMem. With BM25, increasing the anchor ratio
from 3\% to 40\% improves Recall@10 from 88.60\% to 89.90\%.
Without BM25, recall is more sensitive to the anchor ratio.
At ratios of 3\%--10\%, DevMem's selection strategy exceeds
random selection by 6.80--9.60 percentage points, suggesting
that record selection is more consequential when the anchor
budget is limited. At 20\% and 40\%, the two selection strategies
achieve similar recall, suggesting that anchor
selection matters less as more records are encoded.

\begin{figure}[!t]
    \centering
    \includegraphics[width=\columnwidth]
        {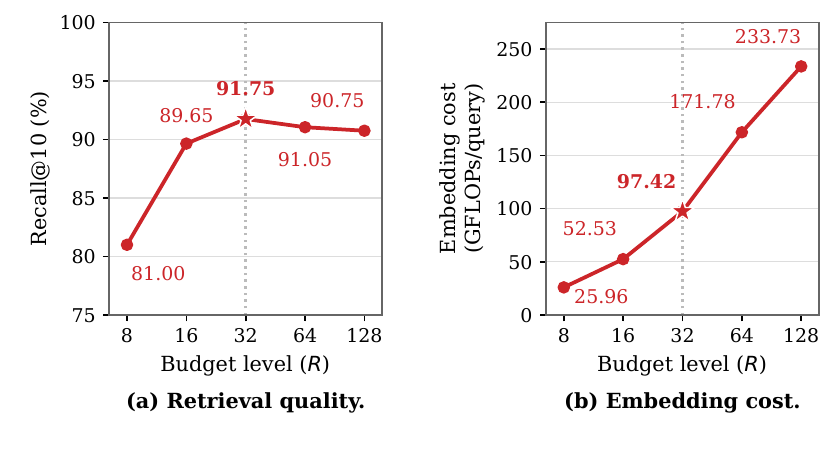}
    \caption{Effect of the query-time encoding budget on
    (a) Recall@10 and (b) embedding computation per query.
    }
    \label{fig:encoding-budget}
\end{figure}

\subsubsection{Query-Time Encoding Budget}

Fig.~\ref{fig:encoding-budget} shows how the online
encoding budget affects Recall@10 and embedding
computation per query. We vary $R$ from 8 to 128,
setting both the record and passage limits to $R$
($B_R=B_F=R$). Stars mark the current configuration,
$R=32$.

Recall@10 increases from 81.00\% at $R=8$ to
91.75\% at $R=32$, showing that a small budget
limits the benefit of on-demand encoding.
Larger budgets increase computation without
improving recall. At $R=128$, embedding computation
is about 2.4 times that at $R=32$, while Recall@10
decreases slightly to 90.75\%.
Among the tested settings, $R=32$ achieves the
highest recall while avoiding the additional
computation of larger budgets.

\subsubsection{Retrieval Failure Analysis}
\begin{figure}[t]
    \centering
    \includegraphics[width=\columnwidth]{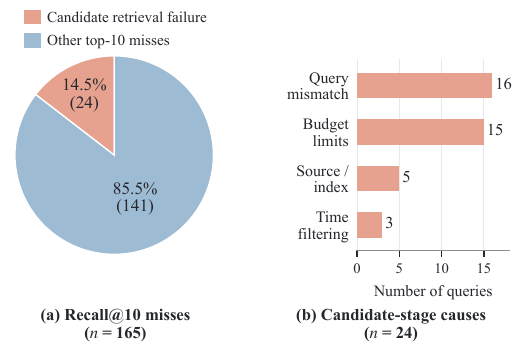}
    \caption{Analysis of retrieval failures.
    (a) Breakdown of queries with Recall@10 misses.
    (b) Causes of candidate retrieval failures.
    A query may have multiple failure causes.}
    \label{fig:retrieval_failures}
\end{figure}

As shown in Figure~\ref{fig:retrieval_failures}, 24 of the
165 Recall@10 misses are candidate retrieval failures.
This indicates that
DevMem retrieves the required evidence for most of
these queries without pre-encoding every record,
while evidence selection under the top-10 budget
remains the main bottleneck. For the remaining 141 queries (85.5\%), all required
evidence is present in the candidate set but is not
fully retained in the top 10. 
Among the 24 candidate retrieval failures, query mismatch
and budget limits are the most frequent diagnostic factors,
affecting 16 and 15 queries, respectively.
These factors overlap because a query can fail to retrieve
the required records through sparse matching and also
encounter budget limits during anchor expansion.
Each query is counted once per factor, so queries affected
by both factors contribute to both counts.

\section{Discussion}

\noindent\textbf{Privacy of Continuous Screen Recording.}
Continuous screen recording may capture sensitive information about users and others. On-device storage reduces exposure to remote services, but does not eliminate the privacy risks of collecting and retaining this information. Our on-device implementation allows users to pause recording, exclude applications, and control retention periods. Additional safeguards should allow users to inspect and delete records, with deletion propagated to derived indexes and embeddings, and restrict mobile agents to authorized records.

\noindent\textbf{Indexing--Query Trade-off.}
Personal memory continuously collects records during everyday mobile
use, while retrieval is triggered only when users need to recall past
information or agents require historical context for a task. A single
browsing session can generate many screen records without requiring
any retrieval, making queries sparse relative to record collection.
This imbalance makes it beneficial to defer some embedding computation
to query time.
The query then provides a clear information need that guides which
content to encode. DevMem uses lexical matching and semantic
anchors to identify relevant candidates and encodes selected passages
within a computation budget, avoiding the cost of pre-encoding every
record.

\section{Conclusion}

In this paper, we present DevMem,
an efficient on-device personal memory
system for retrieving information from
long histories of mobile screen records.
By exploiting semantic similarity within
interaction traces, DevMem selectively
pre-encodes representative passages
and refines relevant records at query time.
It further selects complementary evidence
to support queries requiring information
from multiple observations.
We implement and evaluate DevMem on
a mobile-screen benchmark and mobile devices.
Experimental results demonstrate that
DevMem improves retrieval and answering
quality while significantly reducing
memory construction and storage costs
compared with existing approaches.

\bibliographystyle{ACM-Reference-Format}
\bibliography{references}

\end{document}